\documentclass[11pt]{article}

\usepackage[final]{acl}

\usepackage{times}
\usepackage{latexsym}
\usepackage{enumitem}
\usepackage{amsmath}
\usepackage{multirow}
\usepackage{booktabs}
\usepackage{multirow}
\usepackage[T1]{fontenc}
\usepackage[utf8]{inputenc}

\usepackage{microtype}

\usepackage{inconsolata}

\usepackage{graphicx}

\title{Learning What to Trust: From Heterogeneous Operational Feedback to Calibrated Reasoning-Enabled Security Triage}

\author{Diana-Nicoleta Grigore, Daniel Sava, Ruxandra-Maria Caba \\
  CrowdStrike, Romania \\
  \texttt{\{diananicoleta.grigore, vasile-daniel.sava, ruxandra.caba\}@crowdstrike.com}}

\begin{document}
\maketitle
\begin{abstract}
In recent years, security operations centers (SOC) have been constrained less by detection coverage than by analyst time: alert volume routinely exceeds review capacity. By contrast, the supervision that these analysts generate is abundant, since every resolved ticket carries a verdict and often a short supporting comment. Such operational feedback is attractive but difficult to learn from, being incomplete, heterogeneous across security providers, and uneven in quality across analysts. In this work, we turn this feedback into a triage model returning a verdict, a routable confidence estimate, and an inspectable reasoning trace. A suite of LLM judges scores tickets for consistency, evidential grounding, and independent verdict reproduction; these signals select training data, while the judges' explanations supervise reasoning at no additional cost. Moreover, we compose separately trained classification and reasoning adapters through a geometry-guided module-wise merge, adding no inference overhead. Judge-based selection gains 4 macro-F1 points over size-matched random selection, and our merge recovers most of the classifier's high-confidence accuracy while retaining traces that other strategies degrade or eliminate.
\end{abstract}

\section{Introduction}
Third-party security triage operates over a stream of individually resolved detections drawn from network, endpoint, cloud, identity, or another security product, each exposing different telemetry, alert semantics and severity scales. The decision remains the same throughout: whether a detection is malicious or benign, and whether it warrants further analyst attention. Making this decision consistently across providers and customer environments is difficult, increasingly at scale \cite{alertfatigue2025, humanAIteaming2024, alertprioritisation2024, maxam2024thirdparty}. Every resolved case, however, leaves behind a potentially valuable training signal: an analyst verdict and, when available, a supporting comment. These capture decisions made under real operational conditions, but their value as supervision depends on their quality. 

Existing triage systems primarily optimize the verdict. Data-centric learning and post-training offer tools for ordering training examples \cite{bengio2009curriculum, kumar2010selfpaced}, extracting supervision from imperfect feedback \cite{ratner2017snorkel} and distilling reasoning into smaller models \cite{hsieh2023distilling}. Applying these to third-party SOC triage requires balancing competing requirements: training must accommodate large amounts of feedback, reasoning must be substantive enough for an analyst to act on without exposing internal detection logic or customer context, and confidence estimates must support reliable routing between automated resolution and human review \cite{chuan2017calibration, yonatan2017selective}. Optimizing these requirements jointly is difficult as reasoning supervision can alter an otherwise strong classifier's predictions and confidence, reward-based reasoning \cite{shao2024deepseek} introduces an additional optimization stage, while serving separate classification and reasoning models introduces additional inference overhead. 

\begin{figure*}[t]
    \centering
    \includegraphics[width=\textwidth]{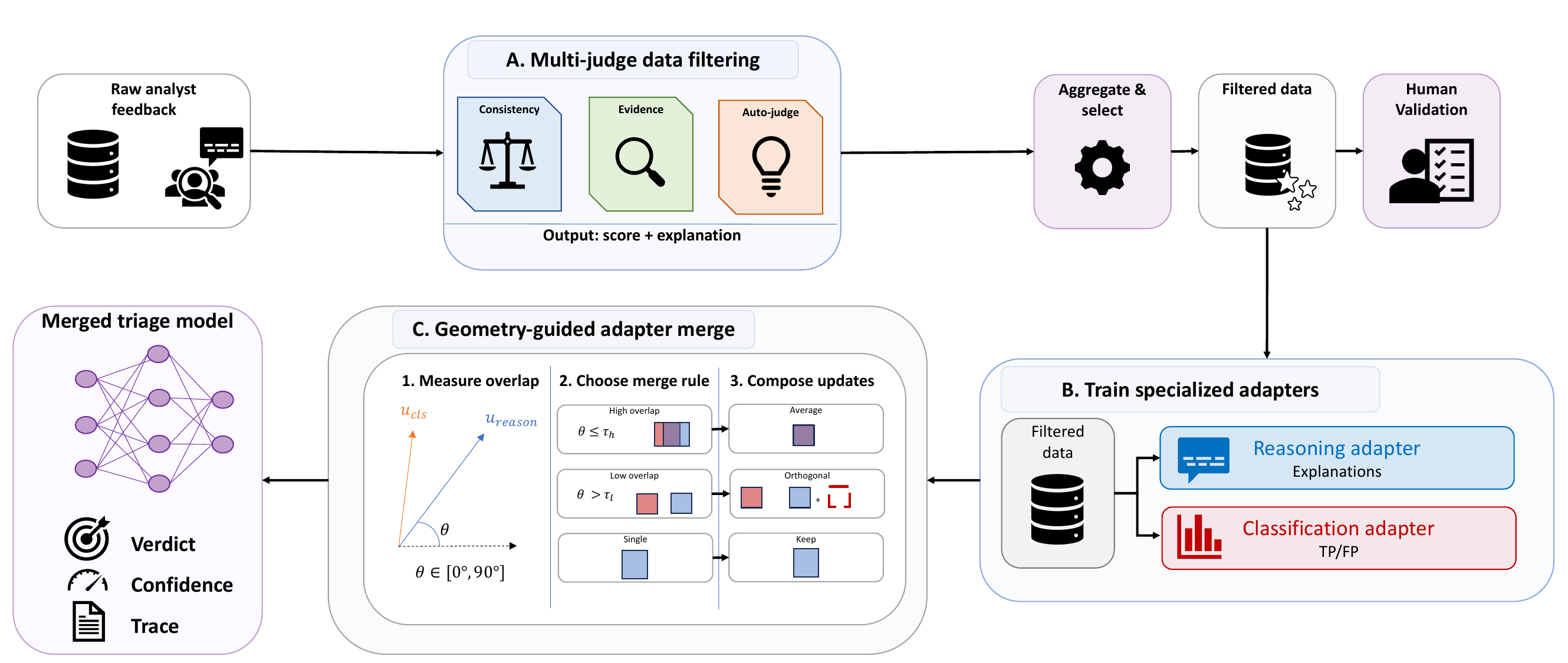}
        \caption{\textbf{Overview of our approach.} \textbf{(A)} Raw analyst-labeled detections are filtered by three LLM judges (Consistency, Evidence, Auto-Judge),
each producing a score and explanation.
\textbf{(B)} Two LoRA adapters are trained on the filtered data: a \emph{reasoning adapter} trained on distilled explanations, and a \emph{classification adapter} trained on TP/FP verdicts. \textbf{(C)} The
adapters are merged according to their 
subspace overlap $s_m$ yielding a single model that emits a verdict, confidence score, and reasoning trace. (Best viewed in color)}
    
    \label{fig:overview}
\end{figure*}

Our pipeline is summarized in Figure~\ref{fig:overview}. A suite of LLM judges scores each resolved ticket for consistency, evidential grounding, and independent verdict reproduction. These signals select the training corpus, and the explanations the judges produce along the way serve as reasoning supervision at no extra cost. We then train classification and reasoning as separate LoRA adapters \cite{hu2022lora} and compose them post hoc into a single model \cite{wortsman2022model, ilharco2023editing}. Our module-wise procedure measures the geometry of the two adapter updates to determine how to combine them, averaging them where their subspaces align and, where they diverge, anchoring on one adapter while injecting only the complementary
directions of the other.

This paper makes three contributions. First, we introduce and validate a multi-judge curation pipeline for heterogeneous operational security feedback. Second, we introduce a geometry-guided, module-wise composition procedure for separately trained classification and reasoning adapters, producing a single reasoning-enabled triage model with routable confidence. Finally, we show that these components interact: reasoning supervision collapses high-confidence classification, and recovering it while keeping traces is a trade-off
that merge strategy determines. Naive averaging destroys traces, TIES and DARE
degrade both, and module-aware composition recovers most of the classification
performance with traces intact.

\section{Related Work}
Our work connects research on automated security alert triage, data curation, reasoning distillation, and model merging, with confidence-based routing as a central operational requirement.

\noindent \textbf{Security alert triage} Similar alerts may correspond to benign triggers, unsuccessful attacks, or genuine compromise \cite{yang2024true}, and at SOC scale this ambiguity is compounded by high alert volumes \cite{alahmadi202299} and variability in analyst decisions, making accumulated triage feedback valuable but imperfect supervision. Existing work seeks to reduce analyst burden through provenance-based ranking \cite{hassan2019nodoze}, context-aware prioritization \cite{liu2022rapid}, and scalable suppression of false EDR alerts \cite{inam2025carbon}. As automated decisions increasingly influence which alerts receive analyst attention, interpretability also becomes important. LLM-based incident analysis highlights the value of explanatory outputs, while exposing risks from unsupported or incomplete reasoning \cite{kramer2025integrating}. Unlike methods that directly automate the next triage decision, we focus on identifying which historical analyst feedback can be trusted and transformed into supervision for both calibrated verdicts and inspectable reasoning.

\noindent \textbf{Data curation} Training on all available data can be suboptimal when examples differ in reliability and learning value. Prior work selects examples based on their utility, including learnability-aware prioritization such as Rho-Loss \cite{mindermann2022prioritized} and influence-based selection such as LESS \cite{xia2024less}. More recent approaches use LLMs to filter and improve noisy data \cite{he2025fine} or assess examples along multiple dimensions such as diversity or dependability \cite{ijcai2025p928}, or readability and cleanliness \cite{zhuang2025meta}. We instead value operational analyst feedback by testing whether decisions are consistent, supported by available evidence, and independently reproducible, then use these signals both to select training data and to derive reasoning supervision.

\noindent \textbf{Model merging} Low-rank adaptation enables distinct capabilities to be learned in compact modules \cite{hu2022lora}, which can be composed without additional training \cite{zhang2023composing}. However, independently learned parameter updates can interfere. TIES trims low-magnitude updates, resolves sign conflicts, and merges updates with agreeing signs \cite{yadav2023ties}, while DARE randomly drops and rescales parameter updates before composition \cite{yu2024language}. Recently, KnOTS aligns LoRA subspaces through SVD before applying existing merging strategies \cite{stoica2025knots}. We instead measure compatibility at each module and use this geometry to determine how adapters are composed, preserving aligned directions while separating conflicting ones.

\section{Method}
\noindent \textbf{Problem Setting} Each resolved ticket provides detection telemetry $x$ (IPs, hostnames, alert metadata), an analyst verdict $y \in \{\text{benign}, \text{malicious}\}$, and an optional supporting comment $c$. We use these records to select reliable labels and derive
reasoning supervision, training separate classification and reasoning adapters before composing them into a single model. At inference the model receives only $x$ and produces a verdict, confidence estimate, and supporting explanation. For evaluation, a held-out benchmark is independently relabelled by a senior analyst with no access to the original verdicts.

\noindent \textbf{Judge Filtering} From manual inspection of resolved tickets, we find that analyst feedback can fail in three distinct ways. The comment may contradict the verdict, the verdict may be unsupported by the alert, or both may be wrong. We test for each with a separate judge. The \textit{consistency judge} sees the telemetry and the analyst comment and asks whether the stated reasoning is coherent with the verdict, returning \textit{consistent} or \textit{inconsistent}. The \textit{evidence judge} asks whether the comment's claims are actually supported by the alert fields, returning \textit{sufficient} or \textit{insufficient}. The \textit{auto-label judge} ignores both and re-derives a verdict from raw telemetry alone, returning TP, FP, or inconclusive. The first two separate coherence from grounding. The third provides an independent check on the verdict itself, and its reasoning traces later supervise the
reasoning adapter (Appendix~\ref{app:prompts}).

\noindent\textit{Filtering strategy.}
We aggregate judgments from two self-hosted open-weight models, Nemotron-3-Super-120B-A12B \cite{nvidia2026nemotron3super} and GPT-OSS-120B \cite{openai2025gptoss}, deployed within our own infrastructure. The consistency filter requires both models to return \textit{consistent}, the auto-label filter requires both independently predicted verdicts to match the analyst label - excluding inconclusive predictions - and the evidence filter requires at least one model to return \textit{sufficient}. We evaluate these individually and through intersections: consistency with auto-label agreement, evidence with auto-label agreement, and all three criteria. The full intersection retains approximately 7\% of the eligible corpus.

% \noindent \textbf{Curriculum Ordering} We order selected records by difficulty using the judge signal as a proxy for learning value: Stage~1 is unambiguous examples where both judge and evidence agree (130K); Stage~2 is moderate cases where one signal is uncertain (90K); Stage~3 adds hard negatives where both judge models predicted TP but the analyst labelled FP (54K).

\paragraph{Reasoning Trace Distillation}
\noindent A classifier trained on analyst verdicts predicts accurately but offers no support for
reviewing its own routing decisions. Simply adding reasoning made the model overconfident, assigning probabilities close to $1.0$ even to incorrect predictions and leaving little room to distinguish cases that require further review.  We address both by distilling reasoning traces from the judge pipeline into a separate adapter.

\noindent\textit{Training Data.} As a byproduct, the auto-label judge generates reasoning enclosed in \texttt{<think>}\ldots\texttt{</think>} tags, followed by the verdict. We can leverage this supervision item, already generated during data curation, without requiring a separate rationale-generation stage.

\noindent\textit{Training objective.}
Let $s=(s_1,\ldots,s_T)$ denote the target sequence containing the reasoning trace and verdict. We optimize standard cross-entropy over all target tokens:
\begin{equation}
\mathcal{L}_{\mathrm{reas}}
= -\frac{1}{T}\sum_{t=1}^{T}
\log p_{\theta_0+\Delta_{\mathrm{reas}}}
(s_t \mid x, s_{<t}).
\end{equation}
where $\theta_0$ denotes the frozen base-model parameters and $\Delta_{\mathrm{reas}}$ the trainable LoRA update. The classification adapter is trained separately on verdict-only targets, allowing the two objectives to be optimized independently before composition.

\paragraph{Geometry-Guided Adapter Merging}
\noindent After reasoning distillation, the model produces coherent traces, but its classification performance and confidence-based routing can deteriorate. Moreover, the separately trained classification and reasoning adapters may differ substantially in update magnitude and direction, making uniform composition unsuitable for some modules. We therefore analyze their subspace structure and relative scales to determine how each adapter pair should be combined, using magnitude normalization and a geometry-guided choice of merge rule.

\noindent\textit{SVD subspace analysis.}
For each module $m$ and adapter $k \in \{\mathrm{cls}, \mathrm{reas}\}$, let
$Q^{(m)}_k$ denote an orthonormal basis for the column space of $B^{(m)}_k$,
obtained by thin SVD. The singular values
$\sigma_1 \geq \dots \geq \sigma_p$ of
$C^{(m)} = (Q^{(m)}_{\mathrm{cls}})^{\top} Q^{(m)}_{\mathrm{reas}}$, with
$p = \min(r_{\mathrm{cls}}, r_{\mathrm{reas}})$, are the cosines of the principal
angles $\theta_1 \leq \dots \leq \theta_p$ between the two column spaces. We
summarise them by their mean:

\begin{equation}
s_m \;=\; \frac{1}{p}\sum_{i=1}^{p} \sigma_i
      \;=\; \frac{1}{p}\sum_{i=1}^{p} \cos\theta_i \;\in\; [0,1],
\label{eq:overlap}
\end{equation}

where $s_m = 1$ indicates identical column spaces and $s_m = 0$ orthogonal ones.
Singular values are clamped to $[0,1]$ for numerical stability. Because $s_m$
depends only on the bases of $B^{(m)}_{\mathrm{cls}}$ and
$B^{(m)}_{\mathrm{reas}}$, it characterises shared output directions rather than
signed agreement between the complete updates.

\noindent\textit{Relative update magnitude.}
We also measure the Frobenius norms of the effective updates, $\|\Delta W_{\mathrm{cls}}^{(m)}\|_F$ and $\|\Delta W_{\mathrm{reas}}^{(m)}\|_F$. Measuring the products rather than individual factors avoids dependence on the scaling ambiguity of the LoRA parameterization. These norms distinguish differences in update strength from differences in subspace overlap. Both analyses operate directly on the low-rank factors, without materializing dense updates or loading the base-model weights.

\paragraph{Merge procedure} \noindent We use the measured overlap to assign a merge rule to each module. Modules with $s_m\geq\tau$ follow a weighted-averaging path, while the rest follow an orthogonal-complement path. This assignment depends on the learned adapter geometry rather than predefined module categories. Modules with negligible updates from both adapters are skipped, those with negligible classification updates retain the reasoning update.

Measured overlap varies across module groups, placing attention K/V projections on the averaging path and Q/O and expert projections on the orthogonal path at $\tau=0.5$. Magnitude ratios vary similarly, motivating normalization before composition (Appendix~\ref{app:geometry}).

\noindent\textit{Magnitude normalization.}
For each module with non-negligible updates from both adapters, we rescale the reasoning adapter's $B$ matrix so that its effective update matches the classification update in Frobenius norm. This compensates for differences in scale arising from separate training and makes the composition coefficients control the relative contributions of comparably sized updates.

\noindent\textit{Per-module composition.}
For high-overlap modules, we take a weighted average of the classification $B$ matrix and the rescaled reasoning $B$ matrix. For low-overlap modules, we project the classification $B$ matrix onto the orthogonal complement of the reasoning column space. We add this projected component to the rescaled reasoning factor, with its contribution controlled by $\lambda$, the \textit{ortho\_scale} parameter. This introduces complementary output directions while leaving the reasoning factor's component within its existing column space unchanged. On both paths, the reasoning adapter's $A$ matrix remains fixed and only $B$ is modified. We set $\lambda = 0.8$ and, on the averaging path, weight the classification and
rescaled reasoning updates $0.3$ and $0.7$ respectively.
The procedure thus combines averaging in shared subspaces with orthogonal augmentation where the learned subspaces differ.

\noindent\textit{Reasoning-adapter pruning.}
Before composition, we apply DARE random pruning \cite{yu2024language} to the reasoning adapter at density $0.5$, leaving the classification adapter unpruned. This sparsifies the reasoning update leaving the classification update intact. Its effect on classification, calibration, and reasoning quality is evaluated empirically.

\section{Experiments}
\subsection{Detection Corpus}
We evaluate on proprietary security detections spanning multiple third-party providers covering identity, network, endpoint, and cloud telemetry. All experiments are offline, conducted on historical detections that are PII-scrubbed prior to use. Train, calibration, and test splits are temporal, as models are trained and thresholds calibrated on detections resolved before a fixed cutoff, and evaluated on detections resolved after it. This way, evaluation reflects generalization to subsequent activity rather than a random partition. We report corpus composition and selection yields as proportions. An independently annotated benchmark of 356 tickets provides expert reference labels for assessing judge reliability and model quality.

\noindent \textbf{Training and evaluation.}
Classifiers are trained on the full eligible corpus, on each of five judge-selected subsets, and on a random subset matched to the size of the strictest filter. All models use NVIDIA Nemotron-3-Nano-30B-A3B-BF16 \cite{nvidia_nemotron_nano_v3_2025} with LoRA on all linear layers (Appendix ~\ref{app:training}). Reasoning experiments compare a dedicated reasoning adapter trained on chain-of-thought traces against post-hoc composition via four merging procedures. Confidence is the probability of the predicted verdict token, normalized over the two-class vocabulary. Predictions are partitioned into HIGH, MEDIUM, and LOW tiers by per-class thresholds selected separately for each configuration on a held-out calibration set to meet a precision floor (Appendix ~\ref{app:thresholds}). HIGH-tier macro F1 is computed over predictions with confidence over the high thresholds. Because these are selected per configuration, HIGH-tier F1 should be read as performance at a matched precision target rather than over a common subset. Full training settings are presented in Appendix~\ref{app:training}.

\subsection{Judge Quality and Data Curation}
We assess judge predictions on a benchmark independently annotated by an analyst and an expert ($n=356$). Expert verdicts are withheld from all judges and used only for evaluation.

\noindent \textbf{Auto-label validation.}
The premise of the paper is that operational feedback is uneven, a phenomenon quantified by
Table~\ref{tab:judge_quality}. On tickets which were revisited, the original analyst verdict agrees only 67\% of the time. A third of operational labels therefore disagree with expert review, which is why selection is needed at all. Against that baseline, individual judges agree with the expert on 75--76\% of the tickets they cover, and two-model consensus reaches 78\%. Judges abstain where the analyst does not, covering 46--67\% of tickets rather than 96\%, so the gain comes from selective coverage rather than better judgement on hard cases.

\noindent \textbf{Reliability of selected feedback.}
A filter is only useful if it retains the tickets whose labels are trustworthy. We test this on a set deliberately enriched for disagreement, so that selection effects are visible.  Table~\ref{tab:judge_quality}B shows the three signals behave differently. Consistency barely moves the contested fraction, and auto-label agreement makes it worse: reproducing a verdict
independently does not imply the analyst and the originating detection agreed on it. Evidence grounding helps substantially but keeps only a third of records. Using all three cuts the contested fraction from 36\% to 19\%, retaining 20\%. The combined filter therefore buys the cleanest labels at the highest cost in volume, and we next ask whether that trade favours downstream classification.

\begin{table}[t]
\centering
\small
\setlength{\tabcolsep}{5pt}
\begin{tabular}{@{}lrr@{}}
\toprule
\multicolumn{3}{@{}l}{\textit{A.\ Judge validation on benchmark ($n=356$)}} \\
\cmidrule(lr){2-3}
Source & Kept (\%) & Agree (\%) \\
\midrule
Analyst labels  & 96 & 67 \\
Nemotron        & 55 & 75 \\
GPT-OSS         & 67 & 76 \\
Both (consensus) & 46 & 78 \\
\midrule
\multicolumn{3}{@{}l}{\textit{B.\ Feedback selection ($n=411$, disagreement-enriched)}} \\
\cmidrule(lr){2-3}
Filter & Kept (\%) & Consist.\ (\%) \\
\midrule
No filter   & 100 & 64 \\
Consistency &  89 & 69 \\
Evidence    &  33 & 74 \\
Auto-label  &  59 & 59 \\
All three   &  20 & 81 \\
\bottomrule
\end{tabular}
\caption{Panel~A: coverage and agreement with the expert on covered items.
Panel~B: fraction retained and the consistent fraction of retained items, where
consistent means the reviewing analyst agreed with the originating detection
verdict. Panel~B uses a set constructed to over-represent contested cases, so its
absolute rates are not comparable to Panel~A; only the ordering across filters is
interpretable. Complements (disagreement, contested) are $100-x$ in both panels.}
\label{tab:judge_quality}
\end{table}

\noindent \textbf{Effect of data selection.}
Individual judge signals are not designed to be used in isolation, as consistency and auto-label alone do not improve over size-matched random selection, since each measures a different and partial notion of label quality. Combined selection achieves the highest macro-F1, 4 points above random, with evidential grounding contributing most of the gain. The combined filter matches evidence-only performance while additionally enriching analyst agreement (Table~\ref{tab:judge_quality}B).

\begin{table}[t]
\centering
\small
\setlength{\tabcolsep}{5pt}
\begin{tabular}{@{}lrr@{}}
\toprule
Selection
& \shortstack{Pool retained\\(\%)}
& \shortstack{HIGH macro-F1\\(\%)} \\
\midrule
Random          & 7.0  & 91.7 \\
Consistency     & 96.3 & 87.2 \\
Auto-label      & 36.5 & 91.9 \\
Evidence        & 13.0 & 95.6 \\
Evidence + auto & 7.3  & 91.1 \\
All signals     & 7.0  & 95.7 \\
\bottomrule
\end{tabular}
\caption{Effect of data selection on HIGH-tier classification, all models trained on equally sized subsets. Evidential grounding carries most of the gain, while consistency and auto-label selection alone do not improve over size-matched random selection. Pool retained is the percentage of the eligible corpus surviving each filter before the common size cap.}
\label{tab:selection}
\end{table}

\subsection{Reasoning and Adapter Composition}
We examine whether post-hoc composition can add reasoning to a classifier without sacrificing the confidence behaviour that routing depends on. Table~\ref{tab:merge} compares the separately trained classification and reasoning adapters with naive averaging, TIES, DARE-based linear composition, and our module-aware procedure. All composition methods use the same source checkpoints and are evaluated on the same held-out tickets.

\noindent \textbf{Recovering high-confidence performance.}
Reasoning-only adaptation collapses HIGH-tier macro-F1 to 46.8 and increases calibration error to 52.8, with mean confidence rising from 0.865 to approximately 1.0 and all predictions assigned to the HIGH tier. Composition recovers much of what is lost, but strategies differ sharply: TIES and DARE reach only 56.7 and 62.8, while module-aware composition reaches 80.4 with substantially lower calibration error. Naive averaging scores 85.1 but eliminates trace generation entirely (Table~\ref{tab:tracequality}), so it does not satisfy the requirement that motivated composition. A gap to the classification-only adapter remains: composition buys inspectable reasoning at a cost of roughly 15 HIGH-tier F1 points. With thresholds calibrated separately for each configuration, the proposed model assigns 59.7\% of predictions to HIGH, compared with 49.5\% for classification only. Additional results on coverage are reported in Appendix \ref{app:routing}.

\begin{table}[t]\centering\footnotesize
\begin{tabular}{@{}p{0.95\columnwidth}@{}}
\toprule
\textbf{Detection:} single TCP packet from a domain controller on a non-standard
port, connection timed out. Network IPS signature, critical severity, MITRE
ATT\&CK tagged. \textbf{Expert label: FP} (legitimate domain
controller replication). \\
\midrule
\textbf{Reasoning only} $\rightarrow$ TP, conf.\ 1.000, \textit{incorrect} \\
``[\ldots] critical severity and confidence. The traffic is internal on an
uncommon port, not associated with any known legitimate service. Connection
timed out, indicating a blocked malicious attempt. Tagged with MITRE
ATT\&CK\ldots'' \\
\midrule
\textbf{Module-aware} $\rightarrow$ FP, conf.\ 0.593, \textit{correct} \\
``A single TCP packet from a domain controller on a non-standard port. Connection
timed out (no response). [\ldots] Without additional context (known application,
expected pattern, successful handshake), the behaviour requires contextual
evidence beyond what is present\ldots'' \\
\bottomrule
\end{tabular}
\caption{Composition corrects the verdict and expresses calibrated uncertainty.
The reasoning-only adapter is confidently wrong; the composed model is correct
and assigns a confidence below the HIGH threshold, so the case would be routed
to review rather than resolved automatically. Traces are excerpted; provider
names and identifiers redacted.}
\label{tab:qualitative}
\end{table}

\begin{table}[t]\centering\small
\setlength{\tabcolsep}{4pt}
\begin{tabular}{@{}lrrr@{}}
\toprule
Configuration & Quality & Coherent (\%) & Length \\
\midrule
Reasoning only  & 0.671 & 79.0 & 412 \\
Proposed        & 0.635 & 82.7 & 287 \\
TIES            & 0.544 & 75.6 & 298 \\
DARE + linear   & 0.482 & 67.4 & 241 \\
Naive averaging & 0.000 & 0.0  & 0 \\
\bottomrule
\end{tabular}
\caption{Trace quality across composition strategies ($N=353$). Quality scores grounded reasoning chains with specific field citations (0--1); Coherent is the fraction of traces rated excellent or acceptable for analyst triage; Length is mean characters. Naive averaging produces no traces. Labels are produced by an LLM judge and verified by an analyst, with 95\% agreement.}
\label{tab:tracequality}
\end{table}

\noindent \textbf{Trace quality.}
Table~\ref{tab:tracequality} shows that composition strategies differ in whether they preserve trace generation. Naive averaging eliminates it entirely, while TIES and DARE degrade quality alongside classification. Module-aware composition retains the highest coherence of any merged configuration, at some cost in field-level grounding. Trace preservation is therefore where composition strategies diverge most, and where classification metrics alone are uninformative. Judge labels were verified by an analyst on 100 traces, with 95\% agreement.

\begin{table}[t]
\centering
\small
\setlength{\tabcolsep}{4pt}
\begin{tabular}{@{}llrr@{}}
\toprule
 & Configuration
 & \shortstack{HIGH\\macro-F1 (\%)}
 & ECE $\downarrow$ \\
\midrule
\multirow{2}{*}{\shortstack[l]{Separate\\adapters}}
 & Classification only & 95.7 & 6.4 \\
 & Reasoning only      & 46.8 & 52.8 \\
\midrule
\multirow{4}{*}{Composition}
 & Naive averaging     & 85.1 & 9.7 \\
 & TIES                & 56.7 & 43.5 \\
 & DARE + linear       & 62.8 & 39.1 \\
 & Proposed           & 80.4 & 26.7 \\
\bottomrule
\end{tabular}
\caption{HIGH-tier classification and calibration across adapter configurations,
using calibration-selected thresholds fixed for evaluation. Module-aware composition
is the strongest merge that preserves trace generation. Naive averaging scores higher
but produces no traces (Table~\ref{tab:tracequality}). Expected Calibration Error (ECE) \cite{chuan2017calibration} measures the bin-weighted absolute gap between confidence and accuracy over the full test set on a $0$--$100$ scale.}
\label{tab:merge}
\end{table}

\section{Conclusion}
We presented a feedback-driven approach for building reasoning-enabled security triage
models from heterogeneous analyst feedback. A third of operational labels disagree
with expert review, and judge-based selection recovers usable supervision from what remains. Our module-aware merge then composes classification and reasoning into a single model
that recovers most of the classification-only accuracy while retaining inspectable
traces, where existing merge strategies sacrifice one or the other. Data selection, reasoning supervision, and adapter composition should be designed jointly.

\section*{Limitations}
Our method requires analyst comments and multiple LLM judgments, introducing an offline curation cost. Judge agreement does not guarantee correctness, and errors in generated reasoning may propagate through distillation. The merge procedure relies on subspace overlap as a proxy for adapter compatibility; it does not guarantee preservation of classification or calibration. Its effectiveness beyond the evaluated base model and adapter configurations remains untested. Finally, the presented evaluation is conducted offline and the reported coverage does not directly translate to automatic resolution rates or reductions in analyst workload.
\bibliography{custom}

\appendix
\section{Judge Prompts}
\label{app:prompts}

Each judge combines a generation prompt (below) with a separate scorer component that maps the generated output to the categorical labels used in \S3. Provider-specific
field aliases in the mapping section are replaced here with a placeholder; the mapping normalises each provider's schema onto canonical, ECS-style field names.

\paragraph{Consistency judge.}
\begin{footnotesize}
\begin{verbatim}
You are an expert SOC analyst reviewing
security ticket quality.

## Ticket
**Alert:** {{ alert_name }}
**Severity:** {{ severity }}
**Resolution:** {{ resolution }}
**Analyst Comment:** {{ analyst_comment }}

## Task
Determine whether the analyst comment
actively contradicts the resolution label.
- Score 0 ONLY if the comment explicitly
  states a conclusion that conflicts with
  the verdict.
  Example: comment says 'no evidence of
  malicious activity' but resolution is
  true_positive.
  Example: comment says 'confirmed malware'
  but resolution is false_positive.
- Empty comments, one-liners ('ok', 'done',
  'fp', 'n/a'), and vague placeholders do
  NOT contradict - score 1.
- If the comment is silent or uninformative,
  that is a documentation problem, not a
  contradiction - score 1.
\end{verbatim}
\end{footnotesize}
\vspace{2pt}
\paragraph{Evidence judge.}
\begin{footnotesize}
\begin{verbatim}
You are a senior threat analyst assessing a
SOC ticket.

## Scope constraint
This system operates at the alert/detection
level only. Host-level telemetry - process
trees, parent/child process chains,
command-line arguments, and registry changes
- is structurally absent and must NOT be
treated as a gap.

## Field name mapping
The detection fields use technical names.
Treat provider-specific aliases as equivalent
to the following canonical attributes: ASN,
geolocation, source IP, destination IP,
destination port, destination domain, file
hash, VPN/proxy flags, user email, target
user email, cloud session ID, occurrence
count, MITRE technique ID, and authentication
result.
[Provider-specific alias list omitted.]

## Verdict
{{ resolution }}

## Analyst comment
{{ analyst_comment }}

## Detection-engine fields
{{ evidence_columns }}

## Task
Write your response in two clearly labelled
sections:

ANALYST REASONING:
Reason through the detection fields in
first-person, as if you are the analyst
triaging this alert for the first time. Walk
through the detection attributes
(source/destination IP, port, domain, ASN,
geolocation, VPN/proxy flags, user email,
authentication result, file hash, occurrence
count, vendor severity, suppression status,
MITRE technique, vendor alert variables).
Explain what each relevant attribute tells
you, and reach the verdict with explicit
reasoning. Write this as clean, direct
analyst thinking.

GROUNDING CHECK:
Compare the analyst comment to the detection
fields. For each specific claim in the
analyst comment, state whether it is
supported by a detection attribute (using the
field name aliases above) or required
external knowledge. Conclude whether the
analyst's reasoning is grounded in the
detection data.

You MUST end your response with this line
(required):
MISSING: <comma-separated detection
attributes the analyst needed but were
absent, or 'none'>
\end{verbatim}
\end{footnotesize}
\vspace{2pt}
\paragraph{Auto-label judge.}
\begin{footnotesize}
\begin{verbatim}
You are a senior SOC analyst performing
blind triage. You have NO access to the
analyst verdict, analyst comment, or any
ticket-level context. Your only input is raw
detection-engine telemetry.

## Detection telemetry
{{ evidence_columns }}

## Task
Based solely on the detection signals above,
classify this alert as:
  TP (true positive) - signals are consistent
      with genuine malicious or suspicious
      activity
  FP (false positive) - signals suggest
      benign, expected, or clearly explained
      behavior
  Inconclusive - signals are insufficient or
      ambiguous; could be either

In your reasoning:
- For TP: name the specific signals (IP
  reputation, payload, anomalous behaviour,
  MITRE technique, etc.) that make this look
  malicious.
- For FP: name the specific signals
  (known-good ASN, sanctioned app, low
  severity, expected geo, blocked/dropped
  traffic, etc.) that make this look benign.
- For Inconclusive: name the specific signals
  that are ambiguous AND list what additional
  data fields would resolve the ambiguity
  (e.g., 'need process tree', 'need geo
  context for this ASN', 'need hash
  reputation', 'need user history'). Do NOT
  cite absence of analyst context or
  resolution as a gap - only detection-level
  gaps.
\end{verbatim}
\end{footnotesize}

\section{Training Configuration}
\label{app:training}

All models fine-tune Nemotron-3-Nano-30B-A3B-BF16 \cite{nvidia_nemotron_nano_v3_2025} with LoRA \cite{hu2022lora} (rank 128, $\alpha=256$, dropout 0.05) applied to all linear layers, for four epochs on packed sequences of up to 16{,}384 tokens. We use AdamW with a learning rate of $1{\times}10^{-4}$ decaying by cosine schedule to $1{\times}10^{-5}$, global batch
size 32 (one sequence per GPU, no gradient accumulation), trained with FSDP2 on 32 H100 SXM GPUs for approximately eight hours per run. Merge hyperparameters are $\tau=0.50$ (overlap threshold), $\lambda=0.80$ (ortho\_scale), an averaging weight of $0.30$ on the high-overlap path, and DARE density $0.50$ applied to the
reasoning adapter only.

\section{Threshold Selection}
\label{app:thresholds}

For each verdict class and tier we sweep candidate confidence thresholds and select the lowest value achieving a target precision floor on the calibration set,
maximising recall among thresholds that meet the floor. Targets are 98/90/80\% for true positives and 99/95/90\% for false positives at HIGH/MEDIUM/LOW respectively. Thresholds are constrained to be monotonically decreasing across tiers and are held fixed for all test and benchmark evaluation.

\section{Adapter Geometry by Module Group}
\label{app:geometry}

\begin{table}[h]\centering\small
\begin{tabular}{lrrl}
\toprule
Module & $s_m$ &
$\|\Delta_\text{cls}\|_F/\|\Delta_\text{reas}\|_F$ & Path \\
\midrule
Attn.\ K/V    & 0.65 & $2.4\times$ & average \\
Attn.\ Q/O    & 0.17 & $2.4\times$ & orthogonal \\
MoE expert    & 0.22 & $1.8\times$ & orthogonal \\
Output proj.  & 1.00$^{\dagger}$ & ---         & skip \\
\bottomrule
\end{tabular}
\caption{Subspace overlap $s_m$ (Eq.~\ref{eq:overlap}) and effective-update
magnitude ratio by module group, averaged within each group. Overlap varies enough across
groups to place them on different merge paths at $\tau = 0.5$. $^{\dagger}$Both
updates are negligible for this module, so the overlap value is uninformative and the
module is skipped rather than averaged.}
\label{tab:svd}
\end{table}

\section{Additional Routing Results}
\label{app:routing}
Table~\ref{tab:routing} extends the main results with per-class precision and recall, HIGH-tier coverage, and AUROC. It also reports joint training with replay as an alternative to our approach. We additionally tested a 10× verdict-token loss weight, which yielded a HIGH-tier macro-F1 of 21.0 and an ECE of 16.6, with zero recall for benign (FP) cases in HIGH.

\begin{table}[t]
\centering
\footnotesize
\setlength{\tabcolsep}{3.5pt}
\renewcommand{\arraystretch}{1.08}
\begin{tabular*}{\columnwidth}{@{\extracolsep{\fill}}lrrrr@{}}
\toprule
\multicolumn{5}{@{}l}{\textit{A.\ Classification, calibration and coverage}} \\
\midrule
Configuration & F1$\uparrow$ & ECE$\downarrow$ 
& AUROC$\uparrow$ & HIGH (\%) \\
\midrule
Classification only & 95.7 & 6.4 & 0.879 & 49.5 \\
Reasoning only      & 46.8 & 52.8 & 0.681 & 100.0 \\
\addlinespace[3pt]
Joint + replay      & 64.6 & 43.5 & 0.803 & 69.9 \\
\addlinespace[3pt]
Naive averaging     & 85.1 & 9.7 & 0.893 & 89.5 \\
TIES                & 56.7 & 43.5 & 0.790 & 98.9 \\
DARE + linear       & 62.8 & 39.1 & 0.814 & 92.8 \\
\textbf{Proposed}   & \textbf{80.4} & 26.7 & 0.846 & 59.7 \\
\midrule
\multicolumn{5}{@{}l}{\textit{B.\ Class-wise HIGH-tier performance}} \\
\midrule
& \multicolumn{2}{c}{Malicious (TP)}
& \multicolumn{2}{c}{Benign (FP)} \\
\cmidrule(lr){2-3}\cmidrule(lr){4-5}
Configuration & P & R & P & R \\
\midrule
Classification only & 97.4 & 89.2 & 97.0 & 99.4 \\
Reasoning only      & 27.4 & 93.0 & 95.0 & 35.1 \\
\addlinespace[3pt]
Joint + replay      & 39.5 & 89.1 & 95.2 & 61.2 \\
\addlinespace[3pt]
Naive averaging     & 84.4 & 68.0 & 92.8 & 97.0 \\
TIES                & 31.6 & 83.2 & 92.4 & 53.3 \\
DARE + linear       & 35.6 & 86.3 & 94.9 & 62.2 \\
\textbf{Proposed}   & 70.0 & 76.5 & 89.5 & 85.9 \\
\bottomrule
\end{tabular*}
\caption{Extended comparison of training and composition
strategies. F1, precision (P), and recall (R) are computed
within the HIGH tier, with F1 macro-averaged across classes.
HIGH (\%) denotes the fraction of detections assigned to
this tier. ECE and AUROC are computed over the full test set.}
\label{tab:routing}
\end{table}

\end{document}